\documentclass[letterpaper]{article} %
\usepackage{aaai2027}  %
\copyrighttext{Accepted to the 5th Deployable AI Workshop (DAI) at AAAI 2027.}
\usepackage[hyphens]{url}  %
\usepackage{graphicx} %
\usepackage{natbib}  %
\usepackage{caption} %
\usepackage{algorithm}
\usepackage{algorithmic}
\usepackage{booktabs}
\usepackage[T1]{fontenc}
\usepackage{array}
\usepackage{adjustbox}
\usepackage{amsfonts}
\usepackage{amsmath}
\usepackage{amssymb}
\usepackage{nicefrac}
\usepackage{xcolor}
\usepackage{pifont}
\usepackage{multirow}
\usepackage{subcaption}
\usepackage{tikz}
\usetikzlibrary{positioning, arrows.meta, calc, shapes.geometric, fit, backgrounds}
\providecommand{\algorithmicreturn}{\textbf{return}}
\providecommand{\RETURN}{\STATE \algorithmicreturn{} }

\newcommand{\sys}{MARS}
\providecommand{\pts}[1]{\ensuremath{\mathit{#1}}}
\DeclareRobustCommand{\TK}[1][]{\textcolor{red}{\textbf{TK}\if\relax\detokenize{#1}\relax\else{} (#1)\fi}}

\title{Surrogate-Guided Measured Search for Cost-Efficient LLM Serving Configurations}
\author{
    Vishwanath Kumaraswamy\textsuperscript{\rm 1}\equalcontrib,
    Rohit Saboo\textsuperscript{\rm 1}\equalcontrib,
    Fatemeh Mansoori\textsuperscript{\rm 1},
    Bharat Bojja\textsuperscript{\rm 1},
    Deepak Gowda\textsuperscript{\rm 1},
    Aditya Aggarwal\textsuperscript{\rm 1},
    Nabeel Ahmad Khan\textsuperscript{\rm 1},
    Prashant Chauhan\textsuperscript{\rm 1},
    Andrei Zinovjev\textsuperscript{\rm 1}\thanks{Work done while at Amazon.},
    Dan Liu\textsuperscript{\rm 1},
    Shixian Cui\textsuperscript{\rm 2}\footnotemark[2],
    Abhishek Tiwary\textsuperscript{\rm 1},
    Andrey Skripka\textsuperscript{\rm 1},
    Abhinav Shankaranarayanan Venkataraman\textsuperscript{\rm 1},
    Shreesha Prabhu Karkala\textsuperscript{\rm 1},
    Laxman Muttineni\textsuperscript{\rm 1},
    Udbhav Govil\textsuperscript{\rm 1},
    Connor Hovanessian\textsuperscript{\rm 1},
    Gabriele L. Norsworthy\textsuperscript{\rm 1},
    Surya Vengadesan\textsuperscript{\rm 1}\footnotemark[2],
    Athanasios Nikolakopoulos\textsuperscript{\rm 1},
    Vidit Bansal\textsuperscript{\rm 1},
    Abhijit Shanbhag\textsuperscript{\rm 1},
    Shruti Dubey\textsuperscript{\rm 1},
    Haohang Huang\textsuperscript{\rm 3},
    Emilio Maldonado\textsuperscript{\rm 1},
    Venessa Tauro\textsuperscript{\rm 1},
    Wisam Hussain\textsuperscript{\rm 1}\footnotemark[2],
    Tao Zhang\textsuperscript{\rm 1},
    Erdinc Basci\textsuperscript{\rm 1},
    Ido Rosen\textsuperscript{\rm 1}
}
\affiliations{
    \textsuperscript{\rm 1}Amazon \quad
    \textsuperscript{\rm 2}Together AI \quad
    \textsuperscript{\rm 3}NVIDIA
}
\begin{document}
\maketitle
\begin{abstract}
Serving cost is a major factor in deploying large language models, and serving one cheaply requires choosing a cloud instance, a serving framework, a numerical precision, a degree of tensor parallelism, and many engine settings. In our measurements, the first four choices change cost by up to $4\times$, while tuning engine settings on a fixed stack usually changes it by only a few percent. These choices interact, and the space is large: 12{,}480--66{,}200 candidate configurations per model and precision setting after removing infeasible ones, with a single-GPU benchmark taking about half a GPU-hour. Existing tools either predict performance offline or tune one engine on hardware the user chooses.

We present \sys{} (Model Acceleration and Recommendation Service), a system that searches all of these choices together. It ranks every candidate with a roofline model built from published hardware specifications, benchmarks a small batch on the target hardware each round, and corrects the model from the measurements. Across five LLMs, with up to four NVIDIA GPU families and two serving frameworks per model, \sys{} measures fewer than 0.3\% of the candidates and finds configurations within about 3\% of the cheapest one measured by any method. On the fixed stacks we tested, published tuners tie it, so its benefit comes from searching the stack. Against a written tuning protocol executed by an agent, its first round costs about as many GPU-hours as the entire protocol and already matches or beats it in the three settings where search costs are comparable. Overall, \sys{} ties the protocol in five of ten settings and costs 7--55\% less in the other five; four of those gains come from selecting a different instance or tensor-parallel degree. On eight production workloads at Amazon, its recommendations reduced serving cost by a median of 20\%.
\end{abstract}

\section{Introduction}
\label{sec:intro}

Serving cost is a main barrier to deploying large language models (LLMs), and in our measurements it depends more on the serving \emph{stack}---the cloud instance, serving framework, numerical precision (e.g., 16-bit BF16 or 8-bit floating-point FP8 weights and KV cache), and tensor-parallel (TP) degree, the number of GPUs one model replica is split across---than on engine settings within a fixed stack.
Organizations deploying models such as Llama~3 70B~\citep{grattafiori2024llama3}, DeepSeek-R1~\citep{deepseek2025r1}, and Qwen3~\citep{qwen2025qwen3} must choose among these options, and the space is large: 12{,}480--66{,}200 candidate configurations per model and precision setting after static pruning.
Tuning by hand means repeated deploy-and-benchmark cycles, each taking about half a GPU-hour including startup and concurrency probing (Appendix~\ref{app:search_cost}).

Searching this space is hard: memory limits, hardware compatibility, and model-specific startup constraints create disconnected feasible regions that black-box tuners must discover through failed runs.
Prior tools predict performance from offline profiles without running candidates~\citep{xu2026aiconfigurator, agrawal2024vidur}, recommend hardware from benchmarks of other models~\citep{lazuka2024llmpilot, balamurugan2026omnipilot}, or tune one engine on given hardware~\citep{cheng2024scoot, bathusha2026llmtuna}. Prediction alone can misrank stacks on new hardware: our port of the simulator-based planner Vidur-Search chose a stack that cost 2.19$\times$ more than the one live measurement found (Appendix~\ref{app:blackbox}).
To our knowledge, no prior research system measures candidates while jointly choosing the stack and engine settings.

We introduce \textbf{\sys{}} (Model Acceleration and Recommendation Service)\footnote{\sys{} is available at \url{https://github.com/amzn/MARS}.}, which ranks every candidate with a roofline surrogate built from published hardware specifications, benchmarks a small batch on the target hardware each round, and corrects the surrogate from the measurements. The prior needs no initial random measurements, and because the candidate set is finite, \sys{} rescores every candidate after each round.
In our evaluation, \sys{} stops after 2--4 rounds, benchmarking 16--32 configurations. We compare it with Protocol-Tuned, a written tuning protocol that an agent executes so that it is repeatable and its cost can be counted. \sys{}'s first round of eight benchmarks uses about as many GPU-hours as Protocol-Tuned spends in total, and matches or beats its final configuration in the three settings where both search costs are directly comparable.

Our contributions are:

\begin{itemize}

    \item \textbf{Joint, measured cross-stack search.} \sys{} searches instance type, serving framework, precision, TP, and engine settings together, minimizing cost per million tokens under a latency target, with a hardware prior recalibrated per GPU family and framework, and a discount for failure-prone knob values (Section~\ref{sec:method}).

    \item \textbf{Evaluation.} Engine settings on a fixed stack usually change cost by a few percent, while stack choices change it by up to about $4\times$. Across ten model--precision settings, \sys{} ties Protocol-Tuned in five and costs 7--55\% less in the other five. On the fixed stacks tested, published tuners tie \sys{}, indicating that its main benefit comes from searching the stack (Section~\ref{sec:e2e}).

    \item \textbf{Deployment results and lessons.} On eight production workloads, \sys{}'s recommendations reduced serving cost by a median of 20\% (Section~\ref{sec:production}), and we report lessons from building and running the system (Section~\ref{sec:discussion}).
\end{itemize}

\section{Related Work}
\label{sec:related}

Prior systems either search broad deployment spaces using offline models, learn hardware recommendations from previous benchmarks, or live-benchmark a narrower user-specified deployment.

\textbf{Serving engines and fleet planners.}
Serving systems optimize batching, KV-cache management (the stored attention keys and values of earlier tokens), kernels, and phase placement~\citep{yu2022orca, kwon2023vllm, nvidia2024trtllm, agrawal2024sarathi, sglang2024, zhong2024distserve, dao2024flashattention2}; \sys{} treats the engine and its settings as decision variables. Fleet and cluster systems manage placement, parallelism, routing, or model-variant selection across heterogeneous, preemptible, energy-constrained, or fixed resources~\citep{mei2025helix, jiang2024hexgen, jiang2025thunderserve, miao2024spotserve, mao2025skyserve, stojkovic2025dynamollm, gujarati2020clockwork, romero2021infaas, li2023alpaserve}. BOute~\citep{jiang2026boute} co-optimizes query routing, GPU allocation, and parallelism on heterogeneous GPUs by multi-objective Bayesian optimization (BO) over a profiled simulator, without tuning engine settings or precision.

\textbf{Analytical and simulation-based planners.}
These rank configurations by predicted performance without deploying candidates during the search. The roofline model~\citep{williams2009roofline}, also applied to LLM inference~\citep{yuan2024llmviewer}, bounds throughput by compute and memory bandwidth. LLMCompass, LLMServingSim, and APEX~\citep{zhang2024llmcompass, cho2024llmservingsim, lin2027apex} simulate inference or serving, and Splitwise~\citep{patel2024splitwise} sizes per-phase machine pools from profiled prefill and decode models. AIConfigurator~\citep{xu2026aiconfigurator} searches TRT-LLM, vLLM, and SGLang configurations for a given GPU system from a kernel database profiled offline. Vidur-Search~\citep{agrawal2024vidur} chooses the GPU SKU, parallelism, batching, and scheduler from a simulator that requires profiling each model. Meta's deployment study~\citep{meta2026deployment} enumerates millions of hardware, parallelism, and runtime configurations in a simulator validated against hardware measurements, without searching precision. \sys{} instead starts from published specifications and corrects its prior with a few dozen live measurements, over a space that also includes the serving framework and precision.

\textbf{Learned recommenders.}
LLM-Pilot~\citep{lazuka2024llmpilot} recommends the cheapest GPU type and count for an unseen LLM from characterizations of other LLMs, with the serving framework fixed. OmniPilot~\citep{balamurugan2026omnipilot} recommends a GPU type, tensor-parallel degree, and precision for single-node vLLM at default engine settings, with conformally calibrated prediction intervals~\citep{romano2019cqr}. M\'elange~\citep{griggs2024melange} solves an integer linear program over offline GPU profiles for the cheapest mix of GPU types, with the engine and its settings fixed. \sys{} needs no corpus of other models, also searches engine settings, and returns measured configurations.

\textbf{Search-based tuners with live benchmarking.}
Sequential model-based optimization includes GP-based BO~\citep{snoek2012practicalbo, shahriari2016bo} and random-forest methods such as SMAC~\citep{hutter2011smac}, and OtterTune~\citep{vanaken2017ottertune} maps a new database workload to previously tuned ones. $\pi$BO~\citep{hvarfner2022pibo} and BOPrO~\citep{souza2021bopro} add a prior on the location of the optimum, whereas \sys{}'s prior predicts throughput for every candidate from hardware specifications. CherryPick~\citep{alipourfard2017cherrypick} and Morphling~\citep{wang2021morphling} choose cloud VM or inference-service resources from a few test runs, without LLM serving frameworks or precision. SCOOT~\citep{cheng2024scoot} tunes one engine's parameters, including tensor parallelism, for a fixed model and GPU with constrained BO, excluding quantization and dollar cost. llm-tuna~\citep{bathusha2026llmtuna} searches vLLM settings and parallelism with Optuna on given hardware. OptiKIT~\citep{santavas2026optikit} combines a quantization quality gate with a TPE search on a fixed GPU type, which complements \sys{}, since \sys{} does not enforce a quality floor. SageMaker AI's inference recommendations~\citep{aws2026sagemakergenairec} benchmark candidates on up to three user-selected instance types.

\section{Problem Formulation}
\label{sec:formulation}

\textbf{Configuration space.}
Let $\mathcal{C} = \bigcup_{h \in \mathcal{H},\, f \in \mathcal{F}} \{h\} \times \{f\} \times \Theta_{h,f}$ denote the configuration space, where $\mathcal{H}$ is the set of hardware options, $\mathcal{F}$ is the set of serving frameworks, and $\Theta_{h,f}$ is the set of parameters of framework $f$ on hardware $h$ (the tensor-parallel range depends on the instance's GPU count), such as parallelism degree, precision, batching limits, KV-cache settings, and scheduling flags.
A configuration $c = (h, f, \theta) \in \mathcal{C}$ specifies a complete deployment. We call the instance type, serving framework, precision, and tensor-parallel degree of a configuration its \emph{stack}, and the remaining parameters in $\theta$ its \emph{runtime knobs}. One \emph{benchmark} (or evaluation) measures one configuration as described below.

\textbf{Objectives.}
For a workload $W$ (input and output length distributions), we measure aggregate output throughput $T_{\text{agg}}(c, W)$ [tokens/s], P99 time-to-first-token (TTFT) $L^{\text{TTFT}}_{P99}(c, W)$ [ms], and cost per million output tokens (\$/Mtok). Client concurrency is not part of $c$: the benchmark probes concurrency levels for 90\,s each, bisects to the highest level whose P99 TTFT meets the latency target, and measures that level for 300\,s. TTFT and time per output token (TPOT) are measured server-side; P99 TPOT is reported but not constrained.
\begin{equation}
\text{Cost}(c, W) = \frac{\text{Price}(h) \cdot \text{TP}(c) / G(h)}{3600 \cdot T_{\text{agg}}(c, W)} \times 10^6 \quad [\$/\text{Mtok}]
\label{eq:cost}
\end{equation}

where $\text{Price}(h)$ is the on-demand hourly price of instance type $h$ (us-west-2, 2026-10-14; Appendix~\ref{app:pricing}), $G(h)$ its number of GPUs, and $\text{TP}(c)$ the tensor-parallel degree, so the numerator is the hourly cost of the GPUs used. This equals the cost of filling the instance with $G(h)/\text{TP}(c)$ identical replicas, as for a service large enough to fill it, assuming linear scaling, which we do not measure (Section~\ref{sec:discussion}).

\textbf{Optimization problem.}
Static pruning (Section~\ref{sec:pruning}) reduces $\mathcal{C}$ to a finite candidate set $\tilde{\mathcal{C}} \subseteq \mathcal{C}$. We seek
\begin{equation}
c^* = \arg\min_{c \in \tilde{\mathcal{C}}} \text{Cost}(c, W)
\label{eq:objective}
\end{equation}
subject to:
\begin{alignat}{2}
L^{\text{TTFT}}_{P99}(c, W) &\;\leq\; L_{\max}                              &\qquad& \text{(SLO constraint)} \label{eq:slo}       \\
\text{Mem}(c, W) &\;\leq\; M_{\text{dev}}(h)                         &\qquad& \text{(per-GPU memory)} \label{eq:mem}
\end{alignat}

In~\eqref{eq:mem}, $\text{Mem}(c, W)$ is the memory one GPU of the configuration needs and $M_{\text{dev}}(h)$ the memory of one GPU of instance $h$; Section~\ref{sec:pruning} describes how the constraint is enforced.
Constraint~\eqref{eq:slo} bounds the P99 TTFT of each configuration by $L_{\max} = 2{,}000$\,ms. Because $T_{\text{agg}}$ is measured at the highest concurrency that meets the target, the constraint holds by construction for every measured configuration; a configuration is infeasible when no concurrency level meets it. P99 TTFT can jump within one concurrency step, so selections can sit well below the target: for Qwen3 4B with BF16 only, 480 concurrent requests gave 0.49\,s and 512 gave 7.9\,s.

\textbf{Quality.} Quality is not part of the objective. We assume it depends only on the precision tuple (weight and KV-cache data types) and, instead of enforcing a quality floor, search each model with BF16 only and with FP8 allowed (Section~\ref{sec:experiments}). The BF16-only results do not depend on this assumption.

The optimum $c^*$ is defined over this pruned set for one workload, latency target, framework version, and pricing snapshot. Benchmarking the set exhaustively would take more than 1{,}500 GPU-hours for Qwen3 4B with BF16 only.

\section{Method: Surrogate-Guided Configuration Search}
\label{sec:method}

\begin{figure*}[t]
\centering
\includegraphics[width=\textwidth]{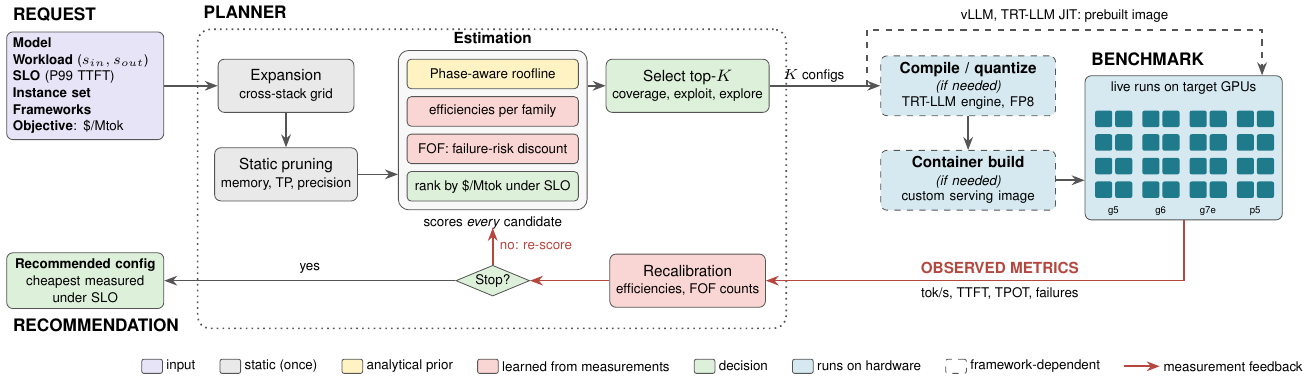}
\caption{\sys{} system overview. The planner expands the request into a cross-stack configuration grid and statically prunes infeasible candidates. Each round, the estimator scores every remaining candidate (roofline prior, per-family efficiencies, failure-risk discount) and ranks them by predicted cost, and a batch of $K$ is benchmarked on the target GPUs. Measurements recalibrate the estimator until a stopping rule fires. In our evaluation, the search stopped after 2--4 rounds.}
\label{fig:overview}
\end{figure*}

\sys{} prunes infeasible candidates from the configuration space, then searches the pruned space through an iterative loop: \emph{score} all candidates with an analytical surrogate, \emph{benchmark} a batch of $K$, \emph{recalibrate} the surrogate from observations, and \emph{repeat} until a stopping rule fires.
Figure~\ref{fig:overview} illustrates the pipeline and Algorithm~\ref{alg:mars} provides pseudocode.

\subsection{Static Pruning}
\label{sec:pruning}

Static pruning drops configurations that cannot run: TP must divide the number of attention heads and not exceed the GPU count, FP8 weights require compute capability $\geq 8.9$ (Ada Lovelace or newer), and framework-specific rules apply (e.g., TRT-LLM requires TP to divide the KV heads). Because the engine allocates the KV cache dynamically (PagedAttention~\citep{kwon2023vllm}) from the memory left at runtime, the memory check (Constraint~\eqref{eq:mem}) requires only that the sharded weights fit, $P \cdot b_w / \text{TP} \leq g(c) \cdot M_{\text{dev}}(h)$ for $P$ parameters, $b_w$ bytes per weight, and \texttt{gpu\_memory\_utilization} $g(c)$. One request of the maximum context length must also fit in that budget, or the engine refuses to start.
Configurations that pass these checks but fail at runtime (out-of-memory, or model-specific limits such as vLLM refusing \texttt{max\_num\_batched\_tokens} below 2{,}496 for Gemma 4 31B) are deprioritized by FOF (Section~\ref{sec:fof}), so Constraint~\eqref{eq:mem} is enforced both before and during the search.

\subsection{Phase-Aware Roofline Surrogate}
\label{sec:roofline}

The surrogate decomposes inference into two phases: \textbf{prefill}, which processes the prompt in parallel and is typically compute-bound, and \textbf{decode}, which generates output tokens autoregressively and is typically memory-bound, because each step reads all model weights and the growing KV cache.
For each phase it counts the FLOPs and bytes per GPU from the model architecture (parameters, layers, attention and KV heads, head dimension), the precision, TP, and the workload's input and output lengths, which are replaced after each round by the measured medians; for mixture-of-experts models, FLOPs count only the active experts while memory counts all parameters (formulas in Appendix~\ref{app:surrogate_details}).

For each phase, the roofline model~\citep{williams2009roofline} bounds execution time:
\begin{equation}
    t_{\text{phase}} = \max\!\left(\frac{\text{FLOPs}}{\text{PeakCompute} \cdot \eta_{\text{MFU}}},\;\frac{\text{Bytes}}{\text{PeakBW} \cdot \eta_{\text{MBU}}}\right)
    \label{eq:roofline}
\end{equation}
where PeakCompute is the device's peak dense throughput at the configuration's weight precision, PeakBW its memory bandwidth, and $\eta_{\text{MFU}}$ and $\eta_{\text{MBU}}$ hardware utilization efficiencies (initially $0.5$ and $0.7$ for every framework, then recalibrated from observations).
Tensor-parallel communication $t_{\text{comm}}$ is modeled as two ring all-reduces per layer over the GPU interconnect (Appendix~\ref{app:surrogate_details}).

Total predicted throughput is:
\begin{equation}
    \hat{T}(c) = \frac{B \cdot s_{\text{out}}}{t_{\text{prefill}} + t_{\text{decode}} + t_{\text{comm}}}
    \label{eq:throughput_pred}
\end{equation}
Equation~\eqref{eq:throughput_pred} treats the $B$ sequences as one batch that is prefilled and then decoded; it does not model the overlap of prefill and decode under continuous batching, an error left to recalibration.

\textbf{Software knobs.}
The roofline batch is $B = \max(1, \lfloor \texttt{max\_num\_seqs} \cdot \texttt{gpu\_mem\_util} \rfloor)$, a linear heuristic that keeps predictions ordered within a stack but is not capped by KV-cache capacity, so cross-stack levels can be wrong until recalibration. The surrogate does not model the TTFT target, which only the measured concurrency search enforces (Section~\ref{sec:formulation}). An FP8 KV cache halves KV bytes in the decode bandwidth term; the extra concurrency it allows enters only through measurement. Candidates are ranked by predicted cost per million tokens.

\subsection{Iterative Search Algorithm}
\label{sec:algorithm}

\begin{algorithm}[t]
\small
\caption{\sys{} Surrogate-Guided Search}
\label{alg:mars}
\begin{algorithmic}[1]
\REQUIRE Pruned candidates $\tilde{\mathcal{C}}$, candidates per round $K$, max rounds $R$, budget $N_{\max}$, predicted-cost margin $\delta$, improvement threshold $\tau$
\ENSURE Cheapest measured feasible configuration $c^*$
\STATE Initialize roofline surrogate with default MFU/MBU values
\STATE Score all $c \in \tilde{\mathcal{C}}$: $\hat{T}(c) \leftarrow \textsc{RooflineEstimate}(c)$
\STATE $\mathcal{B} \leftarrow \emptyset$ \COMMENT{benchmarked set}
\FOR{round $r = 1, \ldots, R$}
    \STATE $\mathcal{S}_r \leftarrow \textsc{SelectBatch}(\tilde{\mathcal{C}} \setminus \mathcal{B}, K)$ \COMMENT{stratified + exploit + explore}
    \STATE Benchmark $\mathcal{S}_r$ on real hardware $\to$ observed $T(c)$ for each $c \in \mathcal{S}_r$
    \STATE Record successes/failures $\to$ update FOF counters
    \STATE $\mathcal{B} \leftarrow \mathcal{B} \cup \mathcal{S}_r$
    \STATE \textsc{Recalibrate}($\{(\hat{T}(c), T(c)) : c \in \mathcal{S}_r\}$) \COMMENT{update MFU, MBU, $\eta_{\text{fw}}$}
    \STATE Re-score all $c \in \tilde{\mathcal{C}} \setminus \mathcal{B}$
    \IF{\textsc{ShouldStop}($\text{Cost}^*_{\text{obs}}, \tilde{\mathcal{C}} \setminus \mathcal{B}, \delta, \tau, N_{\max}$)}
        \STATE \textbf{break}
    \ENDIF
\ENDFOR
\STATE $c^* \leftarrow \arg\min \{\text{Cost}(c) : c \in \mathcal{B} \text{ measured and feasible}\}$
\RETURN $c^*$
\end{algorithmic}
\end{algorithm}

\textbf{Batch selection} (line 5) fills the $K$ slots in three tiers:
(i)~the best-predicted candidate of each (instance type, framework) group; a group keeps its slot while it is unmeasured, or while it has a configuration that met the latency target and its best prediction is within twice the cost of the best such group (a group whose measured configurations all missed the target regains its slot only after its best prediction improves by 10\%). In the first round every group is unmeasured, so with four instance families and two frameworks this tier fills all eight slots;
(ii)~exploit slots, taken round-robin across frameworks from the best-predicted candidates, until half the batch is filled (none if tier~(i) already fills half);
(iii)~explore slots, sampled per framework from candidates whose score (inverse predicted cost) is within 10\% of that framework's best.

\textbf{Stopping conditions} (line 11) trigger when any of:
(a) the lowest surrogate-predicted cost among unmeasured candidates (a point estimate, not a bound) exceeds $(1+\delta)$ times $\text{Cost}^*_{\text{obs}}$, the lowest measured cost that met the latency target (the predicted-cost check);
(b) the best observed cost improved by less than a fraction $\tau$ since the previous check (diminishing returns);
(c) the budget of $N_{\max}$ benchmarks or $R$ rounds is reached.
Checks (a) and (b) apply only after $K$ successful benchmarks (including those that missed the latency target), so early predictions cannot stop the search.

\subsection{Recalibration}
\label{sec:recalibration}

After each round, the surrogate is recalibrated from the round's (predicted, measured) throughput pairs.
The efficiencies are kept separately for each (instance family, framework) group. Each measurement updates $\eta_{\text{MFU}}$ if its dominant phase is compute-bound and $\eta_{\text{MBU}}$ otherwise, to the median over the group's measurements of the ratio of measured to unit-efficiency predicted throughput, capped at 1. A third factor $\eta_{\text{fw}}$ per group absorbs ratios above 1, which signal model error, for example from the batch heuristic or prefix-cache hits.
Each update uses only the current round, so in the first round an efficiency is set from one measurement of its group (details in Appendix~\ref{app:surrogate_details}).

\subsection{Failure-Outcome Factors (FOF)}
\label{sec:fof}

Some configurations pass static pruning but crash at runtime from out-of-memory errors, framework bugs, or incompatible parameter combinations.
\sys{} counts successes and failures per (framework, knob, value) across rounds over eight knobs (e.g., \texttt{max\_num\_seqs}, KV-cache dtype, \texttt{max\_num\_batched\_tokens}); neither the instance type nor TP is a key, and only configuration failures update the counts.
A candidate's failure risk is the average failure rate of its knob values (Equation~\eqref{eq:fof}, Appendix~\ref{app:surrogate_details}), and its predicted throughput is discounted by $\max(1 - \text{risk}(c),\; 0.05)$, so FOF deprioritizes failure-prone values rather than excluding them.

\section{Experiments}
\label{sec:experiments}
\textbf{Setup.}
We evaluate five open-weight LLMs: Qwen3 4B, Qwen3.5 9B, Nemotron Nano 12B v2, Mistral Small 24B Instruct 2501, and Gemma 4 31B.
Candidate instances are g5 (NVIDIA A10G), g6 (L4), g7e (RTX PRO 6000 Blackwell), and p5 (H100); tensor parallelism ranges over powers of two up to the instance's GPU count.
The frameworks are vLLM v0.29.0 and, where it supports the model, TensorRT-LLM 1.2.1 (PyTorch backend, the latest stable release in October 2026). Qwen3.5 9B, which 1.2.1 does not support, uses TensorRT-LLM 1.4.0rc2 (Appendix~\ref{app:implementation}).
The workload is the opening user turn of each ShareGPT conversation~\citep{sharegpt2023}, as in conversational serving, with output capped at 2{,}048 tokens and thinking turned off, identical for every model, arm, and method. Short prompts with variable-length outputs make throughput sensitive to batching and scheduling.
The latency target is P99 TTFT $\leq$ 2{,}000\,ms.
\sys{} uses a budget of 64 benchmarks, $K = 8$ candidates per round, at most 10 rounds, $\delta = 0.05$, and $\tau = 0.02$ (Section~\ref{sec:algorithm}).

\textbf{Precision arms.}
Each model is searched twice, as separate experiments: \emph{BF16-only} (BF16 weights and KV cache) and \emph{FP8-allowed} (BF16 or FP8 for weights and for the KV cache).
Reporting the arms separately shows which gains do not come from lower precision.

\textbf{Default.}
The Default arm runs the framework's own defaults (vLLM v0.29.0) at TP1 on the instance \sys{} selected for that model and arm, measured with the same benchmark.
Because the instance is \sys{}'s choice, on rows where the instance, framework, precision, and TP match, the Default isolates the effect of the runtime knobs.

\textbf{Protocol-Tuned (agent-executed).}
Protocol-Tuned is the main practical baseline: a fixed, written tuning procedure (Appendix~\ref{app:protocol_algorithm}), executed by an agent, so it can be repeated and its cost counted; no person tuned the configurations.
It starts from vLLM v0.29.0 defaults, sets TP with a sizing rule (TP\,1 whenever the weights fit on one GPU; otherwise the smallest TP at which the weights use at most 60\% of the engine's memory budget), and benchmarks the default BF16 configuration once on each candidate instance family, keeping the cheapest instance that meets the latency target.
A decision table then reads the last measurement (throughput saturation, KV-cache use, preemptions, queueing) and changes one knob at a time: GPU memory fraction, \texttt{max\_num\_seqs}, \texttt{max\_num\_batched\_tokens}, performance mode, prefix caching, and, as a last rule, doubling TP; in the FP8-allowed arm, its first step enables FP8 weights and KV cache.
A change is kept only if it lowers cost by at least 1\% while meeting the latency target, for at most 10 benchmarks per arm. No \sys{} output, measurement, or prediction is an input to any decision, and every decision is logged.

\textbf{Noise and reference set.}
A configuration is feasible if its final level meets the TTFT target with at most 0.1\% failed requests, for every method.
The pooled standard deviation of a single 300\,s measurement is about 1.4\% of cost, so we treat cost differences below 4\% ($\approx 2\sqrt{2}\,\sigma$, the threshold for two single measurements) as ties. Repeats of the same configuration stayed within 2.3\% of their mean (Appendix~\ref{app:variance}). Protocol-Tuned selections are the mean of three repeats where repeats exist ($^{b}$ in Table~\ref{tab:e2e}).
Every method uses the same benchmark harness, workload, latency target, framework version, and pricing (Appendix~\ref{app:pricing}). Benchmarks that fail for reasons unrelated to the configuration (node or container-start failures) are not counted as configuration failures but are included in the search cost.
Gaps are reported to the best configuration in the \emph{reference set}, the union of every configuration measured for a model by any method; it covers about 1\% of the candidates (Appendix~\ref{app:search_cost}), so the gap is to the best measured configuration, not to the optimum of the candidate set.

\subsection{End-to-End Results}
\label{sec:e2e}

Table~\ref{tab:e2e} compares \sys{} with Protocol-Tuned and with the framework defaults.
\sys{} is cheaper than Protocol-Tuned beyond the tie threshold in five of the ten model--precision settings and ties it in the other five. Without Gemma 4 31B, the BF16-only geometric-mean ratio vs.\ Protocol-Tuned drops from 1.20$\times$ to 1.03$\times$.
In four of the five wins, the two methods chose different stacks.
With FP8 allowed, \sys{} selected g7e for Qwen3 4B, Qwen3.5 9B, and Mistral Small, while Protocol-Tuned stayed on p5 at 1.30$\times$, 1.14$\times$, and 1.24$\times$ the cost. The protocol probes instances in BF16, where g7e costs about twice as much as p5, and does not revisit the instance after enabling FP8. For Qwen3 4B, probing with FP8 enabled would choose g7e and tie \sys{}.
For Gemma 4 31B with BF16 only, \sys{} selected TP4 on p5 (charged as 4 of the 8 H100s) at \$1.0296/Mtok, while Protocol-Tuned stayed at TP1 on g7e at \$2.2909, a ratio of 2.23$\times$ under per-GPU pricing (Equation~\eqref{eq:cost}). Its sizing rule sets TP1 whenever the weights fit on one GPU, and its TP-doubling rule never fired (Appendix~\ref{app:protocol_cases}).
The fifth win, Qwen3.5 9B with BF16 only (1.08$\times$), is on the same stack (p5, TP1, vLLM), so it comes from the runtime knobs.
In the five ties, both methods chose the same stack, except Mistral Small with BF16 only, where \sys{}'s TP2 on p5 doubles throughput on twice the GPUs.

\paragraph{Where the cost comes from.}
With vLLM on a fixed instance, tuning the runtime knobs moves cost by a few percent. For Qwen3 4B, \sys{}, Protocol-Tuned, and the defaults on the same instance differ by about 3\% (BF16) and 0.5\% (FP8, defaults vs.\ \sys{}), and the defaults on \sys{}'s instance are within 2.2\% of \sys{} in three other settings (Table~\ref{tab:e2e}). The exception is Qwen3.5 9B with BF16 only, where the defaults on p5 cost 17\% more than \sys{}'s selection on the same instance. Choosing the stack moves cost by up to 2.23$\times$ (Gemma 4 31B with BF16 only: Protocol-Tuned's g7e at TP1 vs.\ \sys{}'s p5 at TP4), and by up to 4.3$\times$ when the precision changes too (Gemma 4 31B on g7e, Protocol-Tuned's BF16 selection vs.\ FP8).
Precision and framework interact with the instance: allowing FP8 lowered the cheapest Qwen3 4B cost from \$0.1376 to \$0.0903/Mtok and moved it from p5 to g7e, and with BF16 only TensorRT-LLM reached 1.62$\times$ the per-GPU throughput of vLLM on g7e while vLLM was cheaper on p5.

On fixed stacks, published black-box tuners tie \sys{}: llm-tuna~\citep{bathusha2026llmtuna} on Qwen3 4B on one A10G and SCOOT~\citep{cheng2024scoot} on \sys{}'s Nemotron Nano stack after 30 evaluations. vLLM's own tuning tools search only the runtime knobs (Appendix~\ref{app:blackbox}).

\paragraph{Search cost and gap to the best measured configuration.}
For Qwen3 4B, \sys{} stopped after 24 (BF16 only) and 32 (FP8 allowed) benchmarks out of 18{,}312 and 66{,}200 candidates, using 12.9 and 9.5 GPU-hours (Appendix~\ref{app:search_cost}); its picks are within 0.7\% and 1.7\% of the cheapest of the 195 and 601 configurations measured for this model, ties under the noise rule.
For Gemma 4 31B, it stopped after 16 benchmarks in each setting (of 14{,}880 and 38{,}400 candidates; 18.2 and 10.1 GPU-hours), within 3.0\% and 0.5\% of the best measured configuration, and for Mistral Small with FP8 allowed after 32, within 0.3\%.
The first round alone came within 5\% of the best measured configuration in every search except Qwen3 4B with FP8 allowed (10\%, and 3\% in the third round). No search used more than 32 of its 64 benchmarks: the Qwen3 4B searches stopped on diminishing returns and the others on the predicted-cost check.

\subsection{Surrogate Accuracy}
\label{sec:surrogate_search}

Because \sys{} ranks candidates by predicted cost, we measure how well the surrogate orders them with the Spearman rank correlation $\rho$ between predicted and measured \$/Mtok for each model and precision setting, pooled across all GPUs searched and both frameworks. We compute it before any measurement (round 0, the roofline prior) and after recalibration on the round-0 measurements (round 1). Both rounds are scored on the same configurations, leaving out those measured in round 0 (per-model values in Appendix~\ref{app:surrogate_accuracy}).
Round-0 $\rho$ ranges from 0.14 to 0.84 (median 0.57). Recalibration raises $\rho$ in all ten model--precision settings, to 0.33--0.89 (median 0.70); the largest gain is Mistral Small 24B FP8 (0.42 $\rightarrow$ 0.76). The prior does not choose among GPU families on its own: every (instance, framework) group is measured in the first round (Section~\ref{sec:algorithm}), and the prior chooses which configurations to measure next within each group.

\begin{table*}[t]
\caption{End-to-end results (ShareGPT, P99 TTFT $\leq$ 2{,}000\,ms; every row uses vLLM; full configurations: Table~\ref{tab:full_configs}). Throughput: output tokens/s at the highest feasible concurrency. \$/Mtok: Equation~\eqref{eq:cost}. TTFT, TPOT: P99, ms. Protocol: Protocol-Tuned. vs Protocol / vs Default: their \$/Mtok divided by \sys{}'s in the same arm (above 1: \sys{} cheaper; below about 4\%: tie). BF16-only: BF16 weights, default (BF16) KV cache; FP8-allowed: FP8 weights and KV cache. $^{a}$Lower bound: concurrency cap of 1{,}024 reached. $^{b}$Mean of 3 repeats. $^{c}$BF16 weights leave too little KV-cache memory at default settings.}
\label{tab:e2e}
\centering
\footnotesize
\setlength{\tabcolsep}{3pt}
\begin{tabular}{lllccccccc}
\toprule
Model & Method & Arm & Instance / TP & Throughput (tok/s) & \$/Mtok & TTFT & TPOT & vs Protocol & vs Default \\
\midrule
\multirow{6}{*}{Qwen3 4B} & Default & BF16-only & p5 / 1 & 13,468.7 & 0.1419 & 245 & 68.7 & --- & --- \\
 & Protocol & BF16-only & p5 / 1 & 13,474.8 & 0.1418$^{b}$ & 243 & 67.0 & --- & --- \\
 & \sys{} & BF16-only & p5 / 1 & 13,890.8 & 0.1376 & 566 & 49.7 & 1.03$\times$ & 1.03$\times$ \\
 & Default & FP8-allowed & g7e / 1 & 12,680.0$^{a}$ & 0.0908 & 477 & 142.1 & --- & --- \\
 & Protocol & FP8-allowed & p5 / 1 & 16,231.6 & 0.1177$^{b}$ & 854 & 100.0 & --- & --- \\
 & \sys{} & FP8-allowed & g7e / 1 & 12,749.5$^{a}$ & 0.0903 & 710 & 99.8 & 1.30$\times$ & 1.01$\times$ \\
\midrule
\multirow{6}{*}{Qwen3.5 9B} & Default & BF16-only & p5 / 1 & 9,696.9 & 0.1971 & 248 & 71.1 & --- & --- \\
 & Protocol & BF16-only & p5 / 1 & 10,449.6 & 0.1829 & 485 & 74.5 & --- & --- \\
 & \sys{} & BF16-only & p5 / 1 & 11,311.5 & 0.1690 & 316 & 74.4 & 1.08$\times$ & 1.17$\times$ \\
 & Default & FP8-allowed & g7e / 1 & 6,895.4 & 0.1669 & 250 & 73.6 & --- & --- \\
 & Protocol & FP8-allowed & p5 / 1 & 10,581.0 & 0.1806 & 246 & 67.2 & --- & --- \\
 & \sys{} & FP8-allowed & g7e / 1 & 7,294.9 & 0.1578 & 970 & 145.0 & 1.14$\times$ & 1.06$\times$ \\
\midrule
\multirow{6}{*}{Nemotron Nano 12B v2} & Default & BF16-only & p5 / 1 & 5,333.3 & 0.3583 & 405 & 89.1 & --- & --- \\
 & Protocol & BF16-only & p5 / 1 & 5,328.9 & 0.3586 & 461 & 88.5 & --- & --- \\
 & \sys{} & BF16-only & p5 / 1 & 5,365.3 & 0.3562 & 997 & 50.0 & 1.01$\times$ & 1.01$\times$ \\
 & Default & FP8-allowed & p5 / 1 & 5,472.1 & 0.3492 & 374 & 102.0 & --- & --- \\
 & Protocol & FP8-allowed & p5 / 1 & 5,841.2 & 0.3272 & 419 & 80.6 & --- & --- \\
 & \sys{} & FP8-allowed & p5 / 1 & 5,800.4 & 0.3295 & 505 & 104.2 & 0.99$\times$ & 1.06$\times$ \\
\midrule
\multirow{6}{*}{Mistral Small 24B} & Default & BF16-only & p5 / 1 & 4,921.0 & 0.3884 & 479 & 145.6 & --- & --- \\
 & Protocol & BF16-only & p5 / 1 & 5,124.4 & 0.3730 & 463 & 142.0 & --- & --- \\
 & \sys{} & BF16-only & p5 / 2 & 10,330.7 & 0.3700 & 325 & 117.0 & 1.01$\times$ & 1.05$\times$ \\
 & Default & FP8-allowed & g7e / 1 & 6,010.5 & 0.1915 & 721 & 317.1 & --- & --- \\
 & Protocol & FP8-allowed & p5 / 1 & 8,204.0$^{b}$ & 0.2330$^{b}$ & 558$^{b}$ & 144.2$^{b}$ & --- & --- \\
 & \sys{} & FP8-allowed & g7e / 1 & 6,145.9 & 0.1873 & 705 & 312.0 & 1.24$\times$ & 1.02$\times$ \\
\midrule
\multirow{6}{*}{Gemma 4 31B} & Default & BF16-only & \multicolumn{5}{c}{infeasible at TP1$^{c}$} & --- & --- \\
 & Protocol & BF16-only & g7e / 1 & 502.4$^{b}$ & 2.2909$^{b}$ & 1,605$^{b}$ & 75.0 & --- & --- \\
 & \sys{} & BF16-only & p5 / 4 & 7,424.8 & 1.0296 & 271 & 103.5 & 2.23$\times$ & --- \\
 & Default & FP8-allowed & g7e / 1 & 2,162.5 & 0.5322 & 623 & 189.6 & --- & --- \\
 & Protocol & FP8-allowed & g7e / 1 & 2,150.8 & 0.5351 & 550 & 189.2 & --- & --- \\
 & \sys{} & FP8-allowed & g7e / 1 & 2,155.6 & 0.5339 & 678 & 191.1 & 1.00$\times$ & 1.00$\times$ \\

\midrule
\multicolumn{3}{l}{Geo-mean, \sys{} (BF16-only)} & & & & & & 1.20$\times$ & 1.06$\times$ \\
\multicolumn{3}{l}{Geo-mean, \sys{} (FP8-allowed)} & & & & & & 1.13$\times$ & 1.03$\times$ \\
\bottomrule
\end{tabular}
\end{table*}

\subsection{Production Impact}
\label{sec:production}
We applied \sys{} to eight production LLM inference workloads at Amazon 
(Appendix~\ref{app:production}): product attribute extraction, text generation, LLM-as-judge evaluation, item grouping, and distillation labeling, served online and in batch with 1.7B–24B models. Against each workload's production configuration, \sys{} cut cost by $18$--$65$\% (median $20.5$\%). Every FP8 change was validated on the workload's own quality metric. The best change differed by workload. Offline batch jobs gained the most: replacing static with continuous batching cut cost by $65$\%, and tuning scheduler and memory settings roughly doubled throughput ($46$\%--$51$\%). FP8 quantization further cut costs by $20$\% for a 9B generation model (quality within $\pm0.6$ pp where deployed), by $21$\% for a judge with long inputs and short outputs, by $30$\% for a 24B model on H100, and by $18$\% for a second workload on the 9B configuration. Re-running \sys{} after serving-engine upgrades, about a quarter apart, cut cost by about $20$\%, demonstrating the value of automatically reoptimizing.
\section{Lessons from Deployment and Limitations}
\label{sec:discussion}

\textbf{Lessons from building and running \sys{}.}
(1)~\emph{The stack decides cost, and its parts interact.} Enabling FP8 changed the cheapest instance for three models, and Gemma 4 31B's cheapest tensor-parallel degree depended on the instance (Section~\ref{sec:e2e}). A procedure that fixes these choices one at a time missed the cheaper combinations, although a different probe order (Qwen3 4B) or probe size (Gemma 4 31B) would have found them.
(2)~\emph{Single measurements near the latency limit are unreliable.} One slow 90\,s probe can end the concurrency search early and halve the measured throughput (Appendix~\ref{app:variance}), so a winner should be repeated before it is deployed.
(3)~\emph{Start-up failures are frequent and predictable.} In one search, 14 of 32 benchmarks were TensorRT-LLM 1.2.1 configurations with an FP8 KV cache that cannot start on g7e and g6, and on g6 none of the configurations \sys{} selected for the three largest models started. Keying failure statistics by instance family, not only by framework, would have avoided most of these.
(4)~\emph{The metric decides part of the answer.} The Gemma 4 31B comparison changes from 2.23$\times$ under per-GPU pricing to a tie under single-replica pricing, and a TTFT-only target admits slow token rates (limitations 3 and 4).

\textbf{Generalization and workloads.}
Our evaluation covers four NVIDIA GPU families, two serving frameworks, and one workload. The roofline needs only peak FLOPS and memory bandwidth, which are published for other accelerators, but the efficiency factors must be calibrated on each new target, and we have not validated \sys{} on non-NVIDIA hardware. A different input distribution, such as long-document summarization instead of short chat turns, may change the optimal configuration.

\textbf{Limitations.}
(1) Configurations whose costs differ by less than 4\% (the tie threshold for two single 300\,s measurements) cannot be reliably ordered; a selected configuration's cost is the minimum of noisy single measurements and is biased low (Section~\ref{sec:experiments}).
(2) Quality is assumed to depend only on the precision tuple and was not measured for the FP8 selections. Framework-specific quantization kernels may degrade it, so an FP8 selection should be checked on the task's own quality metric before deployment, as in our production use (Section~\ref{sec:production}).
(3) Only P99 TTFT is constrained, so a selection can meet the target with a token rate slow enough for interactive users to notice (lesson 4): with FP8 allowed, the Mistral Small and Gemma 4 31B selections have P99 TPOT of 312 and 191\,ms.
(4) Cost charges only the GPUs a configuration uses (Equation~\eqref{eq:cost}), assuming the instance is filled with replicas that scale linearly. For a single replica on the smallest instance holding its GPUs, the comparisons with the defaults are unchanged, the advantage of g7e grows, and Gemma 4 31B with BF16 only becomes a tie (Appendix~\ref{app:pricing}); \sys{} could search instance sizes as a further dimension.

\section{Conclusion}
\label{sec:conclusion}
We presented \sys{}, which searches the instance, serving framework, precision, and engine settings together, ranking every candidate with a roofline prior from published hardware specifications and correcting it from a few rounds of measurement. In our evaluation it stopped after 2--4 rounds (16--32 benchmarks), within 3\% of the cheapest configuration measured in each completed search.
Against Protocol-Tuned, \sys{}'s first round cost about as much compute as the whole procedure. Across ten model--precision settings, \sys{} tied it in five and cost 7--55\% less in the other five, four of them because the procedure fixed a different instance or tensor-parallel degree.
The approach applies wherever published hardware specifications give a usable prior and a few dozen benchmarks are affordable, which makes cost-efficient deployment practical without hand-tuning each new model. Future work includes adding measured output quality to the objective, accounting for throughput variability across nodes, and evaluating long-document and multimodal inputs.

\section*{Acknowledgments}
We thank Kshitiz Gupta and NVIDIA for help with NVIDIA libraries and tools. We also thank the Amazon Selection and Catalog Systems team for supporting us in building this system.
\bibliography{references}
\section*{AI Usage Disclosure}
We used AI assistants in three ways. (1)~\emph{Experiments:} the Protocol-Tuned baseline was executed by an AI agent following the written procedure in Appendix~\ref{app:protocol_algorithm}, and agents launched and monitored benchmark runs; all reported measurements come from the benchmark harness, and every agent decision is logged. (2)~\emph{Software:} AI coding assistants helped write and test parts of the system and the analysis scripts; the authors reviewed all code. (3)~\emph{Writing:} AI assistants helped edit the text, check reported numbers against the run records, and check citations against the cited papers; the authors reviewed all text and take responsibility for its content.

\appendix
\section{Instance Pricing}
\label{app:pricing}
All dollar figures in this paper come from one price snapshot: Amazon EC2 On-Demand list prices for us-west-2, taken from the AWS Price List Query API on 2026-10-14 at 22:29 UTC. List prices change over time, so we pinned this snapshot and used it for every search, ranking and reported cost. Table~\ref{tab:pricing} gives the prices, so that readers can compare them with current prices and rescale our results.

\begin{table*}[!t]
    \caption{EC2 On-Demand list prices, us-west-2, snapshot of 2026-10-14 22:29 UTC. The per-GPU price is the instance price divided by the number of GPUs on the instance. GPU memory is the vendor's nominal size.}
    \label{tab:pricing}
    \centering
    \small
    \begin{adjustbox}{max width=\linewidth}
    \begin{tabular}{llrrrr}
        \toprule
        Instance type & GPU & GPUs per instance & GPU memory & \$ per instance-hour & \$ per GPU-hour \\
        \midrule
        g5.xlarge    & NVIDIA A10G                   & 1 & 24\,GB & 1.006    & 1.006   \\
        g5.8xlarge   & NVIDIA A10G                   & 1 & 24\,GB & 2.448    & 2.448   \\
        g6.48xlarge  & NVIDIA L4                     & 8 & 24\,GB & 13.3504  & 1.6688  \\
        g7e.48xlarge & NVIDIA RTX PRO 6000 Blackwell & 8 & 96\,GB & 33.14432 & 4.14304 \\
        p5.48xlarge  & NVIDIA H100                   & 8 & 80\,GB & 55.04    & 6.88    \\
        \bottomrule
    \end{tabular}
    \end{adjustbox}
\end{table*}

\textbf{Query.} Each price is from the \texttt{AmazonEC2} service code with these filters: \texttt{instanceType} = the instance type, \texttt{regionCode} = us-west-2, \texttt{operatingSystem} = Linux, \texttt{tenancy} = Shared, \texttt{preInstalledSw} = NA. A second query that adds \texttt{capacitystatus} = Used returned the same price for every instance type in the snapshot. We take the lowest non-zero On-Demand price per hour. No Savings Plans, Reserved Instance, Spot or capacity-reservation discounts are applied.

\textbf{Cost formula.} For an instance type $i$ with $G_i$ GPUs and list price $P_i$ per hour, a configuration with tensor-parallel degree $\mathrm{TP}$ and measured output throughput $T$ tokens per second costs
\[
\text{\$/Mtok} = \frac{P_i}{G_i} \cdot \frac{\mathrm{TP} \cdot 10^6}{3600 \cdot T}.
\]
A configuration is charged only for the GPUs it uses ($\mathrm{TP}/G_i$ of the instance). Search cost is GPU-hours times the same per-GPU price.

\textbf{Rescaling to other prices.} Cost is linear in the per-GPU price. To restate any reported cost at a different price $P_i'$ for the same instance type, multiply it by $P_i' / P_i$. As a hypothetical illustration, not a price we observed or used: if the p5.48xlarge price were 20\% lower than in Table~\ref{tab:pricing}, every p5 cost reported in this paper would also be 20\% lower. Because each instance type rescales by its own factor, a relative price change between instance families can change which configuration is cheapest.

\textbf{Single-replica pricing.} Equation~\eqref{eq:cost} charges only the GPUs a configuration uses, which assumes the instance is filled with replicas that scale linearly. For a single replica that cannot fill an instance, the cost is that of the smallest instance holding its GPUs: the comparisons with the defaults are unchanged, and the advantage of g7e grows because the single-GPU g7e.2xlarge costs \$3.36/h against \$4.14 per GPU on g7e.48xlarge (the single-GPU p5.4xlarge costs the same \$6.88/h as one p5.48xlarge GPU). Gemma 4 31B with BF16 only becomes a tie: p5 has no 4-GPU size, so \sys{}'s TP4 selection would pay for a whole p5.48xlarge, but the cheapest configuration \sys{} measured under this pricing is g7e at TP1 (\$1.832/Mtok against \$1.860 for Protocol-Tuned).

\section{Implementation Details}
\label{app:implementation}

\sys{} is implemented as a modular Python system with five stages: planning, compilation, container generation, benchmarking, and recommendation.
Each serving framework is encapsulated by a \emph{handler} that owns parameter mapping, constraint validation, and job construction.
Benchmark and model server jobs run as Kubernetes pods on dedicated CPU and GPU nodes (different hosts).
The central surrogate module is about 5{,}000 lines of Python, plus about 5{,}000 lines that record search traces, using Pydantic models throughout.
The analytical estimator requires no ML dependencies beyond NumPy.

\begin{table*}[!t]
    \caption{Full configurations and \sys{} search cost for every model, method, and arm (Table~\ref{tab:e2e}). Default FP8-allowed rows use the defaults with FP8 weights and KV cache on \sys{}'s instance (with the exception of Qwen3.5 9B). GPU-h: GPUs used times the time from container start to the last result, over every benchmark of the search including start-up failures, excluding queueing. Wall-clock: from experiment submission to the final recommendation, summed over the legs of a search. ---: no search (Default and Protocol-Tuned rows). $^{x}$\sys{} searches, showing per-framework best option, on g7e with P99 TTFT $\leq$ 5{,}000\,ms.
TensorRT-LLM is 1.4.0rc2 (PyTorch backend). For each model and framework (vLLM / TRT-LLM), the \$/Mtok (output tok/s per GPU) are
Qwen3 4B 0.223 (5,150) / \textbf{0.151} (7,634);
Qwen3.5 9B 0.232 (4,961) / \textbf{0.201} (5,731);
Mistral Small 24B 0.316 (3,638) / \textbf{0.250} (4,604).
$^{y}$ModelOpt FP8 checkpoint.}
    \label{tab:full_configs}
    \centering
    \small
    \setlength{\tabcolsep}{3pt}
    \begin{adjustbox}{max width=\linewidth}
\begin{tabular}{lll ccccccccc rr}
        \toprule
        Model & Method & Arm & Instance & Fw & TP & Quant & KV & Seqs & Mem & Chunked & Perf & GPU-h & Wall-clock \\
        \midrule
        Qwen3 4B & Default & BF16-only & p5 & vLLM & 1 & none & auto & default & default & default & default & --- & --- \\
         & Protocol-Tuned & BF16-only & p5 & vLLM & 1 & none & auto & 1024 & 0.9 & on & balanced & --- & --- \\
         & \sys{} & BF16-only & p5 & vLLM & 1 & none & auto & 1024 & 0.95 & on & throughput & 12.9 & 3.1\,h \\
          & Default & FP8-allowed & g7e & vLLM & 1 & fp8 & fp8 & default & default & default & default & --- & --- \\
         & Protocol-Tuned & FP8-allowed & p5 & vLLM & 1 & fp8 & fp8 & 1024 & 0.95 & on & balanced & --- & --- \\
         & \sys{} & FP8-allowed & g7e & vLLM & 1 & fp8 & fp8 & 1024 & 0.95 & on & balanced & 9.5 & 2.9\,h \\
        Qwen3.5 9B & Default & BF16-only & p5 & vLLM & 1 & none & auto & default & default & default & default & --- & --- \\
         & Protocol-Tuned & BF16-only & p5 & vLLM & 1 & none & auto & 512 & 0.9 & on & balanced & --- & --- \\
         & \sys{} & BF16-only & p5 & vLLM & 1 & none & auto & 1024 & 0.85 & on & throughput & 6.7 & 1.75\,h \\
          & Default & FP8-allowed & p5 & vLLM & 1 & fp8 & fp8 & default & default & default & default & --- & --- \\
         & Protocol-Tuned & FP8-allowed & p5 & vLLM & 1 & fp8 & fp8 & 256 & 0.9 & on & balanced & --- & --- \\
         & \sys{} & FP8-allowed & g7e & vLLM & 1 & fp8 & fp8 & 1024 & 0.95 & on & throughput & 9.7 & 5.7\,h \\
        Nemotron Nano 12B v2 & Default & BF16-only & p5 & vLLM & 1 & none & auto & default & default & default & default & --- & --- \\
          & Default & FP8-allowed & p5 & vLLM & 1 & fp8 & fp8 & default & default & default & default & --- & --- \\
         & Protocol-Tuned & BF16-only & p5 & vLLM & 1 & none & auto & 256 & 0.9 & on & balanced & --- & --- \\
         & \sys{} & BF16-only & p5 & vLLM & 1 & none & auto & 320 & 0.92 & on & throughput & 9.8 & 2.8\,h \\
         & Protocol-Tuned & FP8-allowed & p5 & vLLM & 1 & fp8 & fp8 & 256 & 0.9 & on & balanced & --- & --- \\
         & \sys{} & FP8-allowed & p5 & vLLM & 1 & fp8 & fp8 & 640 & 0.8 & on & throughput & 13.1 & 3.7\,h \\
        Mistral Small 24B & Default & BF16-only & p5 & vLLM & 1 & none & auto & default & default & default & default & --- & --- \\
          & Default & FP8-allowed & g7e & vLLM & 1 & fp8 & fp8 & default & default & default & default & --- & --- \\
         & Protocol-Tuned & BF16-only & p5 & vLLM & 1 & none & auto & 256 & 0.9 & on & balanced & --- & --- \\
         & \sys{} & BF16-only & p5 & vLLM & 2 & none & auto & 256 & 0.92 & on & balanced & 8.4 & 1.6\,h \\
         & Protocol-Tuned & FP8-allowed & p5 & vLLM & 1 & fp8 & fp8 & 512 & 0.9 & on & balanced & --- & --- \\
         & \sys{} & FP8-allowed & g7e & vLLM & 1 & fp8 & fp8 & 768 & 0.95 & on & throughput & 16.9 & 4.9\,h \\
        Gemma 4 31B & Default & BF16-only & p5 & vLLM & 1 & none & auto & \multicolumn{4}{c}{infeasible at TP1} & --- & --- \\
          & Default & FP8-allowed & g7e & vLLM & 1 & fp8 & fp8 & default & default & default & default & --- & --- \\
         & Protocol-Tuned & BF16-only & g7e & vLLM & 1 & none & auto & 512 & 0.9 & on & balanced & --- & --- \\
         & \sys{} & BF16-only & p5 & vLLM & 4 & none & auto & 768 & 0.8 & off & balanced & 18.2 & 3.3\,h \\
         & Protocol-Tuned & FP8-allowed & g7e & vLLM & 1 & fp8 & fp8 & 256 & 0.9 & on & balanced & --- & --- \\
         & \sys{} & FP8-allowed & g7e & vLLM & 1 & fp8 & fp8 & 640 & 0.95 & on & throughput & 10.1 & 3.2\,h \\
         \midrule
\multicolumn{14}{l}{\emph{Framework comparison on one instance (P99 TTFT $\leq$ 5{,}000\,ms; not Table~\ref{tab:e2e} searches)}$^{x}$} \\
Qwen3 4B & Search, vLLM only & BF16-only & g7e & vLLM & 1 & none & auto & 1024 & 0.95 & on & balanced & --- & --- \\
 & Search, TRT-LLM only & BF16-only & g7e & TRT-LLM & 1 & none & auto & 512 & 0.9 & --- & --- & --- & --- \\
Qwen3.5 9B & Search, vLLM only & BF16-only & g7e & vLLM & 1 & none & auto & 1024 & 0.8 & on & balanced & --- & --- \\
 & Search, TRT-LLM only & BF16-only & g7e & TRT-LLM & 1 & none & auto & 768 & 0.9 & --- & --- & --- & --- \\
Mistral Small 24B & Search, vLLM only & FP8-allowed & g7e & vLLM & 1 & fp8 & auto & 1024 & 0.9 & on & balanced & --- & --- \\
 & Search, TRT-LLM only & FP8-allowed & g7e & TRT-LLM & 1 & fp8$^{y}$ & auto & 768 & 0.8 & --- & --- & --- & --- \\
        \bottomrule
    \end{tabular}
\end{adjustbox}
\end{table*}

\subsection{Search Cost Breakdown}
\label{app:search_cost}

Table~\ref{tab:full_configs} gives the GPU-hours and wall-clock time of each \sys{} search. After expand-time pruning, the planner generated 18{,}312 and 66{,}200 candidates for Qwen3 4B (BF16 only, FP8 allowed), 49{,}920 for Nemotron Nano 12B v2 and 59{,}520 for Mistral Small 24B (FP8 allowed), and 14{,}880 and 38{,}400 for Gemma 4 31B. The configurations measured for each of these models by any experiment, the reference set for the gap, cover 0.17--1.1\% of its candidates.

The dollar cost of a search is these GPU-hours priced at the on-demand list prices of Equation~\eqref{eq:cost} (Appendix~\ref{app:pricing}): \$71.81 and \$40.51 for Qwen3 4B (BF16 only, FP8 allowed), \$46.04 for Qwen3.5 9B, \$86.48 for Mistral Small, and \$89.41 and \$43.84 for Gemma 4 31B.
These GPU-hours count only the GPUs each benchmark used; a search that holds whole 8-GPU instances while some of their GPUs sit idle costs more.

\paragraph{Where the GPU-hours go.}
Within one evaluation, a single deployment serves all concurrency levels of the configuration (the 90\,s probes and the 300\,s final level), so the container pull and startup are paid once per configuration. The inference server is, however, restarted between different concurrency levels to purge any caches. The timed concurrency levels account for 45--62\% of the GPU-hours in Table~\ref{tab:full_configs}; the rest is container start-up, model loading, and the gaps between levels. In the two Gemma 4 31B searches, where many configurations failed at start-up, the share is 16\% and 31\%.

\section{Surrogate Accuracy by Model}
\label{app:surrogate_accuracy}
Table~\ref{tab:surrogate_accuracy} gives the per-model, per-precision Spearman $\rho$ summarized in Section~\ref{sec:surrogate_search}.

\begin{table}[!htbp]
\caption{Surrogate cost-ranking accuracy by replay: Spearman $\rho$ between predicted and measured \$/Mtok at round 0 (roofline prior) $\rightarrow$ round 1 (after recalibration on the round-0 measurements), pooled per model and precision across all GPUs searched and both frameworks (vLLM, TensorRT-LLM). Both rounds score the same configurations, which the search had not measured in round 0; one point per measured configuration.}
\label{tab:surrogate_accuracy}
\centering
\small
\begin{tabular}{llc}
\toprule
Model & Arm & Pooled $\rho$ \\
\midrule
Qwen3 4B             & BF16 & 0.84 $\rightarrow$ 0.89 \\
                     & FP8  & 0.70 $\rightarrow$ 0.73 \\
Qwen3.5 9B           & BF16 & 0.59 $\rightarrow$ 0.70 \\
                     & FP8  & 0.35 $\rightarrow$ 0.51 \\
Nemotron Nano 12B    & BF16 & 0.62 $\rightarrow$ 0.69 \\
                     & FP8  & 0.49 $\rightarrow$ 0.53 \\
Mistral Small 24B    & BF16 & 0.14 $\rightarrow$ 0.33 \\
                     & FP8  & 0.42 $\rightarrow$ 0.76 \\
Gemma 4 31B          & BF16 & 0.60 $\rightarrow$ 0.62 \\
                     & FP8  & 0.54 $\rightarrow$ 0.73 \\
\bottomrule
\end{tabular}
\end{table}

\textbf{Additional observations.}
On Mistral Small, round-0 predictions from the cold prior over-estimated throughput by 19--31\% on g7e and 45--55\% on p5, and after one round of recalibration the errors were 2.4--6.1\% on p5 (TP1) and 3.5--20.2\% on g7e.
The KV-cache precision matters a great deal on g7e: for Mistral Small with FP8 weights, FP8 KV-cache configurations reached about 6{,}000--6{,}150 output tokens/s versus about 2{,}990--3{,}390 with a BF16 KV cache at otherwise comparable settings, roughly $2\times$.
The best TensorRT-LLM configuration \sys{} measured for Qwen3 4B on p5 cost \$0.1538/Mtok, 12\% more than the best vLLM configuration.

\section{Surrogate and Recalibration Details}
\label{app:surrogate_details}
This section gives the full surrogate (Section~\ref{sec:roofline}), recalibration (Section~\ref{sec:recalibration}), and FOF (Section~\ref{sec:fof}) formulas.

\textbf{Prefill} (typically compute-bound).
All FLOPs and bytes are per GPU. Per layer, the linear projections and the FFN cost $\mathcal{O}(B \cdot s_{\text{in}} \cdot P/(L \cdot \text{TP}))$ FLOPs, linear in the input length, while attention scores cost $\mathcal{O}(B \cdot (n_h/\text{TP}) \cdot s_{\text{in}}^2 \cdot d_h)$, quadratic in it, for batch size $B$, input sequence length $s_{\text{in}}$, $n_h$ attention heads, and head dimension $d_h$. For short prompts the linear term dominates. The linear terms are charged in all $L$ layers and the attention scores only in the $L_{\text{kv}}$ layers that hold a KV cache (SSM and linear-attention layers are excluded when the model configuration lists its layer types). For mixture-of-experts models, FLOPs count only the active experts' parameters, while memory counts all parameters.

\textbf{Decode} (typically memory-bound): generates output tokens autoregressively.
Each step reads all model weights and the growing KV cache, with FLOPs scaling as $\mathcal{O}(B \cdot P/\text{TP})$ per step but memory traffic scaling as $\mathcal{O}\bigl(P b_w/\text{TP} + 2 B \cdot L_{\text{kv}} \cdot n^{\text{loc}}_{\text{kv}} \cdot d_h \cdot b_{\text{kv}} \cdot (s_{\text{in}} + t)\bigr)$ bytes at decode step $t$, where $n^{\text{loc}}_{\text{kv}} = \max(\lfloor n_{\text{kv}}/\text{TP} \rfloor, 1)$ is the KV heads per GPU, $b_{\text{kv}}$ the bytes per KV element, and the factor 2 covers keys and values.
Here $s_{\text{in}}$ and $s_{\text{out}}$ start from the workload's input and output lengths given in the request (280 and 825 tokens in our runs) and are replaced after each round by the median of the average lengths the benchmarks measured.
Decode FLOPs and bytes are summed over the $s_{\text{out}}$ steps in closed form and the roofline bound is applied to the totals, which slightly underestimates decode time when the binding resource changes during decode.

\textbf{Communication.}
Tensor-parallel communication $t_{\text{comm}}$ is two ring all-reduces per layer, each costing $2(\text{TP}{-}1)/\text{TP} \cdot M / \text{BW}_{\text{ic}}$ for 16-bit activations of size $M = B \cdot s_{\text{in}} \cdot d_{\text{model}}$ (prefill) or $B \cdot d_{\text{model}}$ (each decode step) over the GPU interconnect (NVLink, else a 16\,GB/s PCIe default), summed over layers and decode steps; per-message latency is not modeled.

\textbf{Efficiency update.}
The efficiencies are kept separately for each (instance family, framework) group, and for each inference mode (online serving in all our experiments), and start from the defaults of Section~\ref{sec:roofline}.
Each measurement updates one of them: $\eta_{\text{MFU}}$ if the phase with the larger predicted time (prefill or decode) is compute-bound, $\eta_{\text{MBU}}$ otherwise.
For that factor, let $u = T_{\text{actual}} / \hat{T}_1(c)$, where $\hat{T}_1(c)$ is the roofline prediction before $\eta_{\text{fw}}$ and the FOF discount, rescaled to an efficiency of 1 for the factor being updated (approximately, since the other phase and $t_{\text{comm}}$ do not scale with it).
The efficiency is set to the median of $\min(u, 1)$ over the round's measurements in the group, and a third factor $\eta_{\text{fw}}$ per group, the median of $\max(u, 1)$, multiplies the predicted throughput. A value $u > 1$, measured throughput above the unit-efficiency roofline, is physically impossible and signals model error, for example from the batch heuristic, the mean sequence lengths, or prefix-cache hits that shorten prefill.
Each update replaces the previous value. For TP\,$>$\,1 the ratio also absorbs communication error, because $t_{\text{comm}}$ is not rescaled.
Because each update uses only the current round, an efficiency is often set from one or two measurements of its group (in the first round, one per group).

\textbf{Failure risk.}
\sys{} tracks success and failure counts per (framework, knob, value) across rounds, over eight knobs (\texttt{max\_num\_seqs}, KV-cache dtype, chunked prefill, quantization method, performance mode, prefix caching, \texttt{max\_num\_batched\_tokens}, and \texttt{max\_model\_len}); neither the instance type nor TP is a key. Only configuration failures update the counts; infrastructure failures are retried or discarded. FOF is always on.
The \emph{failure risk} of a candidate is the average failure rate across its knob values:
\begin{equation}
    \text{risk}(c) = \frac{1}{|V(c)|} \sum_{\theta_i \in V(c)} \frac{n_{\text{fail}}(\theta_i)}{n_{\text{fail}}(\theta_i) + n_{\text{succ}}(\theta_i)}
    \label{eq:fof}
\end{equation}
where $V(c)$ is the set of $c$'s knob values with at least one recorded outcome, and $\text{risk}(c) = 0$ when $V(c)$ is empty.
The predicted throughput is discounted by $\max(1 - \text{risk}(c),\; 0.05)$. The average deliberately underestimates joint risk: a value that always fails lowers a candidate's score only partly when its other values have succeeded, so FOF deprioritizes failure-prone values rather than excluding them.

\section{Protocol-Tuned Algorithm}
\label{app:protocol_algorithm}
\providecommand{\ptk}[1]{\textsf{#1}}
\providecommand{\pts}[1]{\ensuremath{\mathit{#1}}}

This section specifies the Protocol-Tuned baseline in full.
Protocol-Tuned is a deterministic observe-diagnose-adjust search that stands in for a human expert tuning one model on one workload for one precision arm.
Each evaluation serves one configuration and measures its concurrency curve; the configuration either improves the incumbent or is reverted, and the search ends when the budget is spent or no rule can fire.
The procedure sees the hardware specifications, the model configuration, the engine documentation, and the measurements of its own evaluations; it sees no predictions and no other method's results.
Given the same measurements, the same concurrency search, the same failure tolerance, and the same operator decisions on borderline sizing cells, every operator makes the same moves.
All Protocol-Tuned runs in Table~\ref{tab:e2e} use vLLM v0.29.0, and this section describes the vLLM version.

\textbf{Inputs and parameters.}
The inputs are the model, with $W(p)$ the weight bytes at precision $p$; the instance families $F$, where each instance size has $G$ GPUs per node, per-GPU memory $M$, CUDA compute capability $cc$, and node price $P$ (\$/h, fixed for the whole study and looked up by instance type; Appendix~\ref{app:pricing}); a sizing table that gives, per (model, precision, family), the size to use (1-GPU or 8-GPU) and marks borderline cells; the workload $D$; and the latency target, P99 TTFT $\leq L$ with $L = 2$\,s.
The parameters are the failure tolerance $\varphi$ of the latency test (percentage of failed requests, default 0), the precision arm (BF16-only or FP8-allowed), the budget $B = 10$ evaluations per arm, the acceptance margin $m = 1\%$, and the quality bar $Q_{\min} = 0.97$ for the FP8-allowed arm.

\textbf{Evaluation and score.}
One evaluation, \textsc{Eval}$(c)$, serves configuration $c$ and runs $D$ over concurrency in one of two ways.
With a \emph{fixed list}, every level runs for the full duration and every level (row) is scored.
With a \emph{bisection}, short probe runs, starting at concurrency 32, bracket the highest level that meets the TTFT limit, and one full-duration final run is made there, stepping down a bounded number of times while the final misses the limit; if no probe level meets the limit, the final runs once at the lowest probe level.
One final row is scored, the last one or, if every final misses, the first; probe rows feed only the signals, and the other finals feed no rule.
A row is SLO-feasible if $\pts{ttft}_{99} \leq L$ and its failed-request share is at most $\varphi$.
The operating point OP is the scored SLO-feasible row with the highest output throughput $\pts{thr}$, and MAX is the highest-concurrency row.
The score is the cost at OP (Equation~\eqref{eq:cost}),
\begin{equation}
\mathrm{cost}(c) = \frac{P \cdot tp / G}{3600 \cdot \pts{thr}(\mathrm{OP})} \times 10^{6} \quad [\$/\text{Mtok}],
\label{eq:protocol_cost}
\end{equation}
with $tp$ the GPUs per replica. On a 1-GPU instance $tp = G = 1$; on an 8-GPU node the remaining GPUs are assumed to run data-parallel replicas of the same configuration, which needs no evaluation, and one GPU of it costs $P / G$. The per-GPU price $P \cdot tp / G$ is also what the probe tie-break compares, and on a fixed instance and $tp$ each Phase-2 step is a throughput comparison.
The score is $\infty$ if no row is SLO-feasible (SLO-infeasible) and $\infty$ for a failed evaluation (out of memory, or the server never becomes ready); failed evaluations are charged.

Algorithm~\ref{alg:protocol_tuned} gives the search, Table~\ref{tab:protocol_rules} the decision table, and Table~\ref{tab:protocol_knobs} the knobs, their defaults, and their ladders.

\begin{algorithm*}[!tp]
\renewcommand{\algorithmiccomment}[1]{\hfill$\triangleright$~#1}
\caption{Protocol-Tuned search for one model, workload, and precision arm. \textsc{Eval}$(c)$ returns the score of $c$ (Equation~\eqref{eq:protocol_cost}). Two consecutive failed evaluations caused by infrastructure, not by the configuration, pause the search for escalation; once confirmed they are not charged.}
\label{alg:protocol_tuned}
\small
\begin{algorithmic}[1]
\REQUIRE $W(p)$; families $F$ ($G$, $M$, $cc$, $P$ per size); sizing table; workload $D$; limit $L$; tolerance $\varphi$; arm; $B = 10$; $m = 1\%$
\ENSURE best accepted incumbent $\pts{inc}$
\STATE $n \gets 0$ \COMMENT{evaluations charged in this arm}
\FORALL[Phase 0: defaults and probes]{$f \in F$}
  \STATE skip $f$, not charged, if $W(\mathrm{bf16}) > 0.9\,M \cdot{}$(GPUs of the largest size of $f$)
  \STATE $s_f \gets$ sizing-table size for (model, BF16, $f$): the 1-GPU size if $W(\mathrm{bf16}) \leq 0.9\,M$, else the 8-GPU size; on a borderline cell (the weights fit, but under about 15\,GB is left for the KV cache at \ptk{mem\_frac} 0.9) or a model the table does not list, the operator decides $s_f$ and records it before the probes; for a family sold only as an 8-GPU node, one GPU of it is the 1-GPU size (cost $P/G$)
  \STATE $t_f \gets$ smallest $t \in \{1,2,4,8\}$ with $t \leq{}$GPUs of $s_f$ and $W(\mathrm{bf16}) / (t \cdot M \cdot 0.9) \leq 0.6$; on a 1-GPU size $t_f = 1$, flagged tight if the ratio exceeds 0.6; on an 8-GPU size where no $t$ meets 0.6 but $W(\mathrm{bf16}) \leq 0.9\,M \cdot 8$, $t_f = 8$, tight
  \STATE \textsc{Eval}(defaults, BF16, TP $t_f$, on $s_f$) \COMMENT{charged to both arms}
\ENDFOR
\IF{some probe is SLO-feasible}
  \STATE $T \gets \{p \text{ feasible} : \min_{p'} \mathrm{cost}(p') > (1-m)\,\mathrm{cost}(p)\}$ \COMMENT{probes tied with the best}
  \STATE $\pts{inc} \gets$ member of $T$ with the smallest $tp$, then the lowest per-GPU price $P \cdot tp / G$
\ELSE
  \STATE $\pts{inc} \gets$ probe with the lowest $\pts{ttft}_{99}(32)$ \COMMENT{skip Phase 1; Phase 2 opens with R1}
\ENDIF
\STATE $\mathcal{K}, \mathcal{S} \gets \emptyset$; $\pts{r2rej} \gets$ false \COMMENT{blocked moves, spent one-shots}
\IF[Phase 1: precision]{arm is FP8-allowed and some probe is SLO-feasible}
  \STATE \textsc{Try}($\pts{inc}$ + FP8 weights + FP8 KV) if $cc(\pts{inc}) \geq 8.9$, else \textsc{Try}($\pts{inc}$ + FP8 KV)
\ENDIF
\LOOP[Phase 2: observe, diagnose, adjust; the instance is fixed, only R8 changes $tp$]
  \STATE \algorithmicif\ $n \geq B$ \algorithmicthen\ \textbf{stop} \COMMENT{budget}
  \STATE \algorithmicif\ $\pts{inc}$ is SLO-infeasible and R1a, R1b, R8 are exhausted \algorithmicthen\ \textbf{stop}; report that the SLO cannot be met and the lowest-TTFT configuration
  \STATE read the signals of $\pts{inc}$ at OP and MAX
  \STATE $a \gets$ first rule of Table~\ref{tab:protocol_rules}, top to bottom, whose condition holds and whose (knob, direction) $\notin \mathcal{K}$, has a next rung, and, for a one-shot knob, $\notin \mathcal{S}$
  \STATE \algorithmicif\ no such $a$ \algorithmicthen\ \textbf{stop} \COMMENT{converged}
  \STATE \textsc{Try}($\pts{inc}$ with $a$'s knob moved one rung in $a$'s direction)
\ENDLOOP
\STATE \textbf{return} $\pts{inc}$
\end{algorithmic}
\renewcommand{\algorithmicrequire}{\textbf{function} \textsc{Try}$(c)$:}
\begin{algorithmic}[1]
\REQUIRE candidate $c$; accept it or revert
\IF{\textsc{Eval}$(c)$ is SLO-feasible, did not fail, meets the quality bar, and $\mathrm{cost}(c) \leq (1-m)\,\mathrm{cost}(\pts{inc})$}
  \STATE $\pts{inc} \gets c$ \COMMENT{accept; the move repeats while its rule holds}
\ELSIF{$c$ is the Phase-1 step}
  \STATE \algorithmicif\ $c$ failed or $cc(\pts{inc}) < 8.9$ \algorithmicthen\ $\mathcal{K} \gets \mathcal{K} \cup \{(\ptk{kv\_prec}, \text{up})\}$ \COMMENT{revert; else R2b may try FP8 KV alone}
\ELSE
  \STATE $\mathcal{K} \gets \mathcal{K} \cup \{(\text{knob}, \text{dir})\}$ \COMMENT{revert; after a failure (R0), no smaller retry}
  \IF{$c$ did not fail, the knob is a ladder knob, and no rule supports the opposite direction at $\pts{inc}$}
    \STATE $\mathcal{K} \gets \mathcal{K} \cup \{(\text{knob}, -\text{dir})\}$
  \ENDIF
  \STATE \algorithmicif\ the move came from R2 \algorithmicthen\ $\pts{r2rej} \gets$ true \COMMENT{failed or not; read by R8}
\ENDIF
\STATE \algorithmicif\ the knob is a one-shot \algorithmicthen\ $\mathcal{S} \gets \mathcal{S} \cup \{\text{knob}\}$
\end{algorithmic}
\end{algorithm*}

\begin{table*}[!t]
\caption{Protocol-Tuned decision table. Rules are checked top to bottom against the incumbent; the first rule whose condition holds and whose action is not blocked fires and moves one knob one rung. R1 holds iff the incumbent has no SLO-feasible row. R2--R6 read OP, so they hold only on an SLO-feasible incumbent (R3's $\pts{sat}$ clause included). $\pts{q} > 0$ if either queue signal is positive. R7 holds whenever it is reached. $x(32)$: signal $x$ at concurrency 32; next: the row above OP.}
\label{tab:protocol_rules}
\centering
\footnotesize
\begin{tabular}{@{}l>{\raggedright\arraybackslash}p{6.0cm}>{\raggedright\arraybackslash}p{3.3cm}>{\raggedright\arraybackslash}p{5.6cm}@{}}
\toprule
 & Signal at the incumbent & Diagnosis & Action (one step) \\
\midrule
R0 & last evaluation failed (out of memory, start-up error) & infeasible step & revert; block that (knob, direction) for the rest of the arm; no retry with a smaller step in that direction \\
R1 & no SLO-feasible row & prefill or queue latency too high at every load & (a) \ptk{batch\_tokens} up; if blocked, (b) \ptk{max\_seqs} down \\
R2 & $\pts{pre} > 0$ at OP, or $\pts{kv} \geq 90\%$ at OP & KV-memory-bound & (a) \ptk{mem\_frac} up (max 0.95); then (b) FP8-allowed arm only: \ptk{kv\_prec} FP8 if not already on (skipped if Phase 1 set it); then (c) \ptk{max\_seqs} down \\
R3 & $\pts{sat}$ false at MAX, or ($\pts{q} > 0$ at OP and $\pts{kv} < 70\%$ and $\pts{sm} < 80\%$) & batch-limited: the scheduler cap binds before memory & \ptk{max\_seqs} up \\
R4 & $\pts{ttft\_cut}$ and $\pts{ttft}_{99}(\text{next}) \leq 1.5L$ and $\pts{itl}_{99}(\mathrm{OP}) < 2\,\pts{itl}_{99}(32)$ & prefill-limited at the knee & \ptk{batch\_tokens} up \\
R5 & $\pts{itl}_{99}(\mathrm{OP}) \geq 2\,\pts{itl}_{99}(32)$ and $\pts{ttft}_{99}(\mathrm{OP}) \leq 0.5L$ & prefill chunks stall decode & \ptk{batch\_tokens} down \\
R6 & $\pts{sat}$ true, $\pts{sm} \geq 85\%$, $\pts{kv} < 90\%$ & compute-saturated & \ptk{sched\_mode} throughput (one-shot) \\
R7 & none of R1--R6 can fire & no signal left & flip \ptk{prefix\_cache} (one-shot) \\
R8 & ($W(p_{\mathrm{inc}}) / (tp \cdot M \cdot \ptk{mem\_frac}) > 0.6$ and R2 fired and was rejected, failed or not) or (R1 still fires after R1a and R1b are exhausted), and the instance has more GPUs; $p_{\mathrm{inc}}$ is the incumbent's weight precision & weights crowd the KV cache, or single-GPU latency floor & \ptk{tp} $\times 2$ (8-GPU sizes only; cost stays per GPU) \\
STOP & no unblocked action & converged & stop \\
\bottomrule
\end{tabular}
\end{table*}

\begin{table*}[!t]
\caption{Protocol-Tuned knobs, Phase-0 defaults, and ladders (vLLM v0.29.0). The engine argument is given once; elsewhere the neutral name is used. The defaults are the engine's no-flag behaviour written out as pinned values.}
\label{tab:protocol_knobs}
\centering
\footnotesize
\begin{tabular}{@{}l>{\raggedright\arraybackslash}p{3.1cm}>{\raggedright\arraybackslash}p{3.0cm}>{\raggedright\arraybackslash}p{3.5cm}>{\raggedright\arraybackslash}p{3.6cm}@{}}
\toprule
Knob & vLLM engine argument & Meaning & Phase-0 default & Ladder / moves \\
\midrule
\ptk{tp} & \texttt{tensor\_parallel\_\allowbreak size} & GPUs per replica & TP rule (Phase 0) & 1, 2, 4, 8 on 8-GPU sizes only; changed only by R8 \\
\ptk{mem\_frac} & \texttt{gpu\_memory\_\allowbreak utilization} & fraction of total GPU memory the engine may use & 0.9 & 0.85, 0.90, 0.95 (cap 0.95) \\
\ptk{max\_seqs} & \texttt{max\_num\_seqs} & cap on running sequences & 1024 if per-GPU memory $\geq$ 70\,GiB and the GPU is not an A100, else 256 & 32, 64, 128, 256, 512, 768, 1024; cap 512 on 24\,GB GPUs \\
\ptk{batch\_tokens} & \texttt{max\_num\_batched\_\allowbreak tokens} & tokens per scheduler step (prefill chunk size) & 8192 if per-GPU memory $\geq$ 70\,GiB and the GPU is not an A100, else 2048 & 512, 1024, 2048, 4096, 8192, 16384 \\
\ptk{chunked\_prefill} & \texttt{enable\_chunked\_\allowbreak prefill} & split long prefills across steps & on & pinned on; never a knob \\
\ptk{sched\_mode} & \texttt{performance\_mode} & scheduler mode & balanced & one-shot: throughput \\
\ptk{prefix\_cache} & \texttt{enable\_prefix\_\allowbreak caching} & reuse the KV cache of shared prefixes & on & one-shot: flip the default \\
\ptk{weight\_prec} & \texttt{quantization} & weight precision & model dtype (BF16) & FP8-allowed arm, $cc \geq 8.9$: FP8 (Phase 1 only) \\
\ptk{kv\_prec} & \texttt{kv\_cache\_dtype} & KV-cache precision & model dtype (BF16) & FP8-allowed arm: FP8 (Phase 1, or R2b) \\
\ptk{max\_len} & \texttt{max\_model\_len} & maximum sequence length & pinned per model and workload & never tuned \\
\bottomrule
\end{tabular}
\end{table*}

\textbf{Signals.}
All signals are read at the incumbent's OP and MAX rows; signals at OP come from the OP row.
$\pts{thr}$ is output tokens per second; $\pts{ttft}_{99}$ is the P99 time to first token, from the server's histogram; $\pts{itl}_{99}$ and $\pts{itl}_{50}$ are the P99 and P50 inter-token latency; $\pts{q}$ is queueing, the mean queue time per request and the mean number of waiting requests ($\pts{q} > 0$ if either is positive); $\pts{kv}$ is KV-cache usage in percent; $\pts{pre}$ is the number of preemptions during the level, never the server's running total; $\pts{sm}$ is GPU SM utilization in percent; and the failed-request share is in percent.
GPU memory used, CPU utilization, and throughput RSD are recorded but read by no rule.
Under a fixed list, next is the next-higher-concurrency row above OP; $\pts{sat}$ (throughput has plateaued) holds if $\pts{thr}(\mathrm{MAX}) \leq 1.03\times$ the $\pts{thr}$ at the next-lower concurrency; and $\pts{ttft\_cut}$ holds if OP is not MAX and the next row failed only on TTFT.
Under a bisection, OP is the final row if it is SLO-feasible; MAX is the highest-concurrency probe row; next is the lowest-concurrency probe row above OP; $\pts{sat}$ applies the same test to the two highest-concurrency probe rows; $\pts{ttft\_cut}$ holds if OP is not MAX and the next row has $\pts{thr} > 0$ and $\pts{ttft}_{99} > L$; $x(32)$ is the concurrency-32 probe row, never a final row at 32; and stepped-down finals are recorded but feed no rule.

\textbf{Defaults and priority.}
The procedure reads the effective engine values back from the server log of the first evaluation on each instance and records them; if any differs from the default column of Table~\ref{tab:protocol_knobs}, the column is corrected for every later model and the evaluation still counts.
When several rules hold, the knob priority is precision (Phase 1) $>$ \ptk{mem\_frac} $>$ \ptk{max\_seqs} $>$ \ptk{batch\_tokens} $>$ \ptk{sched\_mode} $>$ \ptk{prefix\_cache} $>$ \ptk{tp}; the order of the decision table already follows it.
R8 never swaps a 1-GPU instance for its 8-GPU size. One GPU of an 8-GPU node (the 1-GPU size of a family sold only as an 8-GPU node) is not a 1-GPU instance, so R8 may double $tp$ there.

\textbf{Move rules.}
After an accepted step, the same (knob, direction) is tried again next if its rule still holds and no higher rule now fires.
After a rejected step that was not R0, the opposite direction of a ladder knob (\ptk{max\_seqs}, \ptk{batch\_tokens}, \ptk{mem\_frac}) is tried once, only if a rule supports it; otherwise that knob is blocked in both directions.
A rule supports a direction if its action moves the knob that way and its condition holds at the incumbent: \ptk{max\_seqs} up: R3; \ptk{max\_seqs} down: R1, R2; \ptk{batch\_tokens} up: R1, R4; \ptk{batch\_tokens} down: R5; \ptk{mem\_frac} up: R2; \ptk{mem\_frac} down: none.
Blocks persist for the rest of the arm, also after the incumbent changes.
A sub-action is exhausted if its (knob, direction) is blocked, it has no next rung, or (R8) the instance has no more GPUs; a reverted sub-action is blocked, so a rejected one is exhausted.

\textbf{Acceptance.}
A candidate becomes the new incumbent iff all of the following hold; otherwise it is reverted, the incumbent is unchanged, and the next evaluation starts from it.
(1)~$\mathrm{cost}(\text{cand}) \leq (1-m)\,\mathrm{cost}(\pts{inc})$ with $m = 1\%$; an SLO-infeasible incumbent ($\mathrm{cost} = \infty$) is beaten by any feasible candidate.
(2)~The candidate is SLO-feasible at failure tolerance $\varphi$.
(3)~It had no out-of-memory or start-up failure; such a failure counts as one evaluation, and the direction is blocked and not retried.
(4)~It meets the quality bar: trivially in the BF16-only arm; in the FP8-allowed arm, any FP8 configuration (FP8 weights, FP8 KV cache, or both) counts as meeting $Q_{\min} = 0.97$, rechecked outside the budget.
Because $m$ is close to the run-to-run variation of a single measurement (Section~\ref{sec:experiments}), some accepts may be noise; every final is reported with its repeat standard deviation.

\textbf{Budget and stop.}
Each precision arm has its own budget of $B = 10$ evaluations. The probe evaluations run the BF16 defaults, are measured once, and are charged to both arms. Failed evaluations are charged; confirmed infrastructure failures and skipped families (the weights do not fit) are not. The search cost reports the unique GPU-hours, counting shared evaluations once.
The search stops at the first of: the budget is used (shared probes included); no unblocked action remains in the decision table (converged); the incumbent is SLO-infeasible and R1a, R1b, and R8 are exhausted (blocked, rejected, or without a next rung; R8 has none on a 1-GPU instance), in which case the procedure reports that it cannot meet the SLO on that instance, with the lowest-TTFT configuration; or two consecutive failed evaluations are caused by infrastructure rather than the configuration, which pauses the search for escalation.
The final pick is the best accepted incumbent; ties within $m$ go to the lower P99 TTFT, then the smaller $tp$, then the earlier evaluation.

\subsection{Protocol-Tuned Selections That Differ from \sys{}}
\label{app:protocol_cases}
\textbf{Qwen3 4B.} With BF16 only, the procedure did not change the vLLM defaults on p5: every knob change it tried failed to lower cost by more than 1\%. With FP8 allowed, it stayed on p5 at \$0.1177/Mtok, 1.30$\times$ \sys{}'s g7e selection: its instance probes run in BF16, where g7e costs about twice as much as p5, and it does not revisit the instance after enabling FP8; probing the instances with FP8 enabled would choose g7e and tie \sys{}.

\textbf{Gemma 4 31B, BF16 only.} Because Gemma's BF16 weights fit on one GPU, the sizing rule sets TP\,1 on every family; on p5 at TP\,1 no concurrency level met the latency target. On g7e, every run was KV-cache-bound from 64 concurrent requests, so the operating point was 32 concurrent requests, where KV-cache use was about 70\%. The decision table (Table~\ref{tab:protocol_rules}) reaches its TP-doubling rule only through its KV-cache-pressure rule, which reads the operating point and therefore never fired. A rule written after the fact to try TP2 would have found g7e at TP2 at \$1.1767/Mtok, still 1.14$\times$ \sys{}. The procedure also leaves the probe size to the operator when the weights fit one GPU with little memory left for the KV cache; the agent kept the single-GPU size on p5, and the eight-GPU size would have led to TP2, which measures \$1.04/Mtok on p5, a tie with \sys{}.

\section{Comparison with Black-Box Tuners}
\label{app:blackbox}
The roofline prior ranks every candidate before any measurement, from published hardware specifications. \sys{} still measures every (instance, framework) group in its first round (Algorithm~\ref{alg:mars}, line 5), so each family is measured before it can be dropped, and the prior chooses which configurations to measure within each. BO with the same prior as its mean function is the natural comparison, which we did not run.
On a single, fixed stack, black-box tuners are competitive. On Qwen3 4B on one A10G (g5.xlarge), where all three methods selected an FP8 KV cache, llm-tuna's NSGA-II search~\citep{bathusha2026llmtuna} tied \sys{} (\$0.1227 vs.\ \$0.1271/Mtok, medians of three repeats each), while its default TPE search, which optimizes throughput only, cost 13\% more. In this cell, the tuner's objective mattered more than its search method.
We also ran SCOOT~\citep{cheng2024scoot}, as released but with our cost objective, on the stack \sys{} selected for Nemotron Nano 12B v2 (p5, vLLM, BF16), where the stack decision is already made. After 30 evaluations its pick tied \sys{}'s: measured in interleaved pairs on our benchmark, the cost difference was $-0.8\%$ (95\% CI $[-4.0\%, +2.4\%]$). A random-forest BO with the same 30-evaluation budget on the same stack came within 5\% of \sys{}'s best in 4 of 5 seeds, and uniform random sampling needed a median of 23 draws to do so. On the fixed stacks we tested, then, the search method matters little. SCOOT's search of this one stack took 21.6 GPU-hours, while each \sys{} search that chose among instance types took 9.5--18.2 GPU-hours on the other models (Table~\ref{tab:full_configs}).
They do not choose the hardware or framework; \sys{} searches the stacks together and measures each in its first round.
Vidur-Search~\citep{agrawal2024vidur} does choose the instance, but from simulation. We ran it for Qwen3 4B with BF16 only, with our workload, load search and cost objective (we added a closed-loop load generator and profiles for the new GPUs), and measured every pick on our benchmark. On p5 its pick costs \$0.1420/Mtok, within the 4\% tie threshold of \sys{}'s \$0.1376. Across all four instance types it over-predicts g7e throughput 4.2$\times$ and picks g7e, which measures \$0.3011/Mtok, 2.19$\times$ \sys{}'s; Vidur's released toolchain does not run on this GPU, so its g7e profile comes from our port, which may cause part of the error.

\textbf{vLLM's tuning tools.} We also ran vLLM's own tuning tools, \texttt{vllm bench sweep}~\citep{vllm2026benchsweep} and \texttt{auto\_tune}~\citep{vllm2026autotune}, on p5 at TP1 with BF16 for Qwen3 4B, Qwen3.5 9B, and Nemotron Nano. Neither chooses the hardware, framework, precision, or TP. Under vLLM's own benchmark harness (client-side TTFT, a fixed ladder of concurrency levels, \texttt{gpu\_memory\_utilization} fixed at 0.9), the sweep's best configuration cost 1.2--1.5$\times$ \sys{}'s selection; \texttt{auto\_tune} bounds end-to-end latency rather than TTFT, and none of its selections met the TTFT target. These measurements are not directly comparable with ours.

\section{Benchmark Variance}
\label{app:variance}

Away from the TTFT boundary, the maximum deviation of cost per million tokens from its mean across repeats of the same configuration is 2.3\% at 300-second test duration (Table~\ref{tab:variance}), and a single 300\,s run is accurate to about 4\%.

\begin{table}[!htbp]
    \caption{Run-to-run variation of 300\,s measurements: the Protocol-Tuned final configurations, three repeats each .}
    \label{tab:variance}
    \centering
    \small
    \begin{adjustbox}{max width=\linewidth}
\begin{tabular}{lr}
        \toprule
        Test duration & Max deviation from mean (\%) \\
        \midrule
        300 seconds & 2.3 \\
        \bottomrule
    \end{tabular}
\end{adjustbox}
\end{table}

Based on these results, we adopt 300-second test duration for all final benchmark measurements reported in this paper, which reproduced cost per million tokens to within 2.3\% in these repeats. 

\section{Production Impact}
\label{app:production}
Table~\ref{tab:prod-workloads} lists the eight production workloads summarized in Section~\ref{sec:production}.
Each row gives the task, whether it is served online or as an offline batch job, the model and GPU it runs on, and the resulting change in cost per request against the workload's production configuration. Where a workload runs on two GPU types, the two $\Delta$cost values are for those GPUs in the order listed. FP8 marks a model served with dynamic FP8 quantization. Scheduling, batching and memory changes alter outputs only through floating-point non-determinism, and every FP8 change was validated on the workload's own quality metric.

\begin{table*}[!t]
    \caption{Production workloads. $\Delta$cost is cost relative to the workload's production configuration for the particular change.}
    \label{tab:prod-workloads}
    \centering
    \small
    \begin{adjustbox}{max width=\linewidth}
    \begin{tabular}{lllllr}
        \toprule
        Task & Mode & Model & GPU & Change & $\Delta$cost \\
        \midrule
        Text extraction               & Offline & 1.7B      & A10G / L40S     & Static $\rightarrow$ continuous batching & $-65$\,/\,$-67$\% \\
        Multimodal extraction         & Offline & 4B           & A10G / L40S     & Scheduler tuning + frequency penalty     & $-46$\,/\,$-51$\%       \\
        Structured generation         & Online  & 9B, FP8      & A10G / L40S     & FP8 quantization                         & $-20$\%                 \\
        Content regeneration          & Online  & 9B, FP8      & A10G / L40S     & FP8 quantization                         & $-18$\% \\
        Title generation + validation & Online  & 24B       & 4$\times$A10G   & Serving-engine upgrade                   & $-20$\%                 \\
        LLM-as-judge                  & Online  & 12B FP8  & H100            & FP8 quantization                         & $-21$\%                 \\
        Item grouping                 & Online  & 24B FP8  & H100            & FP8 quantization                         & $-30$\%                 \\
        Distillation labeling         & Offline & 14B       & 4$\times$A10G   & Engine upgrade + batch tuning (BF16)     & $-20$\%                 \\
        \bottomrule
    \end{tabular}
    \end{adjustbox}
\end{table*}
\end{document}